\documentclass[
  aps,
  prl,
  reprint,
  superscriptaddress,
  nofootinbib
]{revtex4-2}
\usepackage{amsmath,amssymb}
\usepackage{graphicx}
\usepackage[hidelinks]{hyperref}
\usepackage{xcolor}
\usepackage{lipsum}
\newcommand{\Mp}{M_{\rm p}}
\newcommand{\dd}{\mathrm{d}}

\definecolor{green}{rgb}{0, 0.5, 0}
\newcommand{\arctanh}{\operatorname{arctanh}}
\renewcommand{\Mp}{M_{\rm p}}
\renewcommand{\dd}{\text{d}}
\renewcommand{\Im}{\text{Im}\,}
\newcommand{\Rc}{R_{\rm c}}
\newcommand{\half}{\frac{1}{2}}
\renewcommand{\H}{\mathcal{H}}
\newcommand{\be}{\begin{equation}}
\newcommand{\ee}{\end{equation}}
\newcommand{\bea}{\begin{eqnarray}}
\newcommand{\eea}{\end{eqnarray}}
\renewcommand{\ol}{\overline}

\begin{document}

\title{Bubble nucleation at the horizon: CDL done doubly well}

\author{Thibaut Coudarchet}
\email{thibaut.coudarchet@hotmail.fr}
\affiliation{Institute for Theoretical Physics, Heidelberg University,
Philosophenweg 16 and 19, 69120 Heidelberg, Germany}

\author{Ben Freivogel}
\email{benfreivogel@gmail.com}
\affiliation{ITFA and GRAPPA, University of Amsterdam,
Science Park 904, 1098 XH Amsterdam, The Netherlands}

\author{Bj\"orn Hassfeld}
\email{hassfeld@wisc.edu}
\affiliation{Department of Physics, University of Wisconsin--Madison,
Madison, Wisconsin 53706, USA}

\author{Arthur Hebecker}
\email{a.hebecker@thphys.uni-heidelberg.de}
\affiliation{Institute for Theoretical Physics, Heidelberg University,
Philosophenweg 16 and 19, 69120 Heidelberg, Germany}

\begin{abstract}
For gravity-dominated vacuum decays of de Sitter (dS) space, a direct geometric interpretation of the Coleman–De Luccia transition fails to explain how bubbles of new vacuum can locally form at late times in an exponentially large dS universe. 
We develop a Hamiltonian description in which bubbles nucleate at points and grow off shell to the parent Hubble radius, where they go on shell and expand classically. 
Although infinitely many derivatives become important near the horizon, we succeed in solving the Wheeler–DeWitt equation also in that region, finding a non-zero probability current across the horizon.
\end{abstract}

\maketitle
\paragraph{Motivation---}
String theory predicts the existence of many different low-energy solutions or `vacua', potentially giving rise to a  multiverse \cite{Bousso:2000xa,Susskind:2003kw,Denef:2004ze}. Independently, a multiverse may be a generic feature of quantum gravity.\footnote{A fundamental theory of quantum gravity not generating a multiverse would not only have to be uniquely defined but would also need to admit a unique low-energy solution.}
Understanding how the vacua are populated, with vacuum decay \cite{Coleman:1977py,Callan:1977pt,Coleman:1980aw,Witten:1981gj,Hawking:1981fz,Parke:1982pm,Brown:1988kg,Lavrelashvili:1985vn,Blau:1986cw,Berezin:1987bc,Berezin:1988dz,Farhi:1989yr,Fischler:1989se,Fischler:1990pk,Kolitch:1997bi,Weinberg:2006pc,Brown:2007sd,Horowitz:2007pr,Yang:2009wz,Brown:2011gt,Yang:2012cu,Blanco-Pillado:2016xvf,Bachlechner:2016mtp,Espinosa:2018hue,DeAlwis:2019rxg,Eckerle:2020opg,GarciaEtxebarria:2020xsr,Cespedes:2020xpn,Dibitetto:2020csn,Draper:2021qtc,Cespedes:2023jdk,Hassfeld:2023kpu,Blanco-Pillado:2023aom,Coudarchet:2026evb} playing a particularly important role, is crucial for making predictions for upcoming measurements \cite{Linde:1993nz,Vilenkin:2006xv,Freivogel:2011eg,Linde:1993xx,DeSimone:2008bq,Bousso:2006ev,Hertog:2011ky,Brown:2011ry,Nomura:2012zb,Westphal:2012up,Pedro:2013nda,Hartle:2016tpo,Denef:2017cxt,Carifio:2017nyb,Hassfeld:2022vzk,Khoury:2022ish,Halverson:2026vru} and explaining, e.g.,~the smallness of the measured cosmological constant \cite{Weinberg:1987dv}.
The established approach to computing decay rates \cite{Coleman:1977py,Callan:1977pt,Coleman:1980aw} is based on Euclidean instantons and does not provide a satisfying Lorentzian interpretation of the decay.
In this Letter, we provide a Lorentzian understanding of de Sitter (dS) vacuum transitions, revealing in particular the detailed dynamics of decays that are dominated by gravitational effects.
\paragraph{CDL and Lorentzian geometry---}

The field-theory decay of a false vacuum has been studied by Coleman \cite{Coleman:1977py,Callan:1977pt} and possesses a clear Lorentzian interpretation: Small bubbles can form as quantum fluctuations and then grow through a classically forbidden region, eventually reaching a critical size and starting classical expansion. 
Coleman and De Luccia (CDL) extended the corresponding decay rate calculation to the gravitational case by generalizing the Euclidean bounce formalism \cite{Coleman:1980aw}.
For a transition from a parent dS vacuum 1 to a new dS vacuum 2, their decay rate takes the form
\begin{equation}
\Gamma_{1\to 2}\sim e^{-B_{\rm CDL}}\,,\quad B_{\rm CDL}=S_{\rm E,inst}-S_{\rm E,1}\,.
\end{equation}
Here, $S_{\rm E,inst}$ is the Euclidean action of the instanton solution and $S_{\rm E,1}$ is the Euclidean action of the parent dS vacuum.

\begin{figure}[t]
  \centering
  \includegraphics[width=0.46\textwidth]{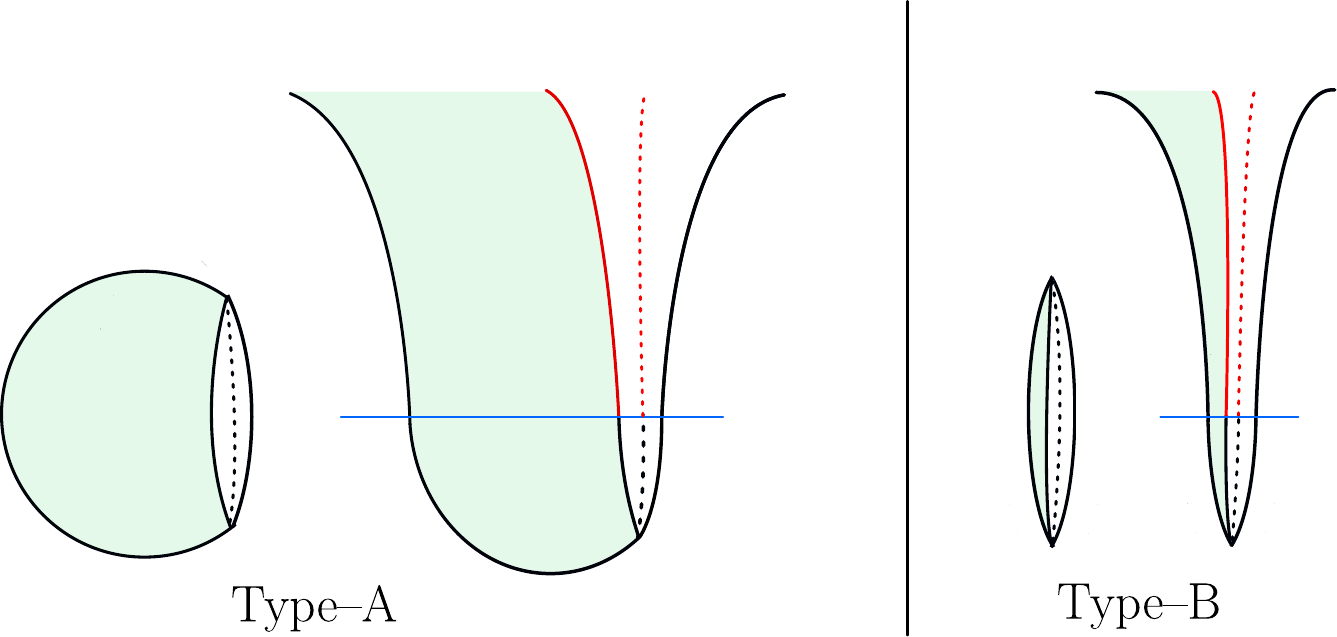}
  \caption{Instanton geometries for Type--A and Type--B dS to dS transitions.}
  \label{fig:instantons}
\end{figure}

As illustrated in Fig.~\ref{fig:instantons}, thin-wall CDL instantons consist of two patches of Euclidean four-spheres, representing the two vacua, glued along a three-sphere, the location of the domain wall. 
Down-tunneling transitions in which gravitational effects do not play a leading role are described by `Type--A' instanton geometries (see Fig.~\ref{fig:instantons} on the left).
They are characterized by one of the two patches of the instanton being larger than a hemisphere.\footnote{To be precise, even for such Type--A down-tunneling transitions gravitational effects become important when the domain wall approaches the equator of the smaller-radius sphere.}
The geometry of the Lorentzian spacetime after the transition is obtained by cutting the instanton in half and gluing its bottom half to the analytic continuation of its top half to Lorentzian signature. 
The result is a spacetime where a small region of the parent dS has been replaced by a bubble of the new vacuum.
The bubble is initially at critical size and then starts expansion (see the right-hand side of the Type--A part in Fig.~\ref{fig:instantons}). 
For small critical bubble radii, the process approaches the field-theory situation.

There exists, however, a parameter regime called `Type--B', with no field-theory limit and a rather mysterious Lorentzian interpretation.
Here, as shown on the right in Fig.~\ref{fig:instantons}, the instanton consists of two patches of four-spheres both smaller than a hemisphere. 
This regime arises when the domain wall tension is large compared to the vacuum energy difference.
When continuing the CDL instanton to Lorentzian signature (see the right-hand side of the Type--B part in Fig.~\ref{fig:instantons}), one realizes that most of the parent vacuum has disappeared in the transition. The same observation holds for Type--A up-tunneling transitions.
As we will see below, this observation leads to pathologies if one considers the nucleation of a bubble at late times, when the spatial three-sphere of the parent dS vacuum has become exponentially large. 
Since the best available de Sitter constructions in string theory \cite{Giddings:2001yu,Kachru:2003aw,Balasubramanian:2005zx,Conlon:2005ki} feature high-tension flux-changing domain walls, the understanding of Type--B decays is a pressing issue.\footnote{As shown in \cite{Johnson:2008kc,Johnson:2008vn,Aguirre:2009tp}, these flux-changing domain walls are unstable, such that the true decay rate may differ significantly from the CDL result. One goal of the present work is to provide the technical tools for studying, in a next step, this critical issue.}

Penrose diagrams provide a useful way to visualize the wall trajectories.
 Figure 2 shows the Type–A and Type–B trajectories in the parent dS spacetime.
 Here, $T$ denotes global conformal time and $\alpha$ the polar angle of the spatial three-sphere.
The corresponding metric is given by
\begin{equation}
\dd s^2=\frac{1}{H^2\cos^2(T)}(-\dd T^2+\dd\alpha^2+\sin^2(\alpha)\dd\Omega_2^2)\,,
\end{equation}
with $H$ the Hubble constant.
\begin{figure*}[t]
  \centering
  \includegraphics[width=0.35\textwidth]{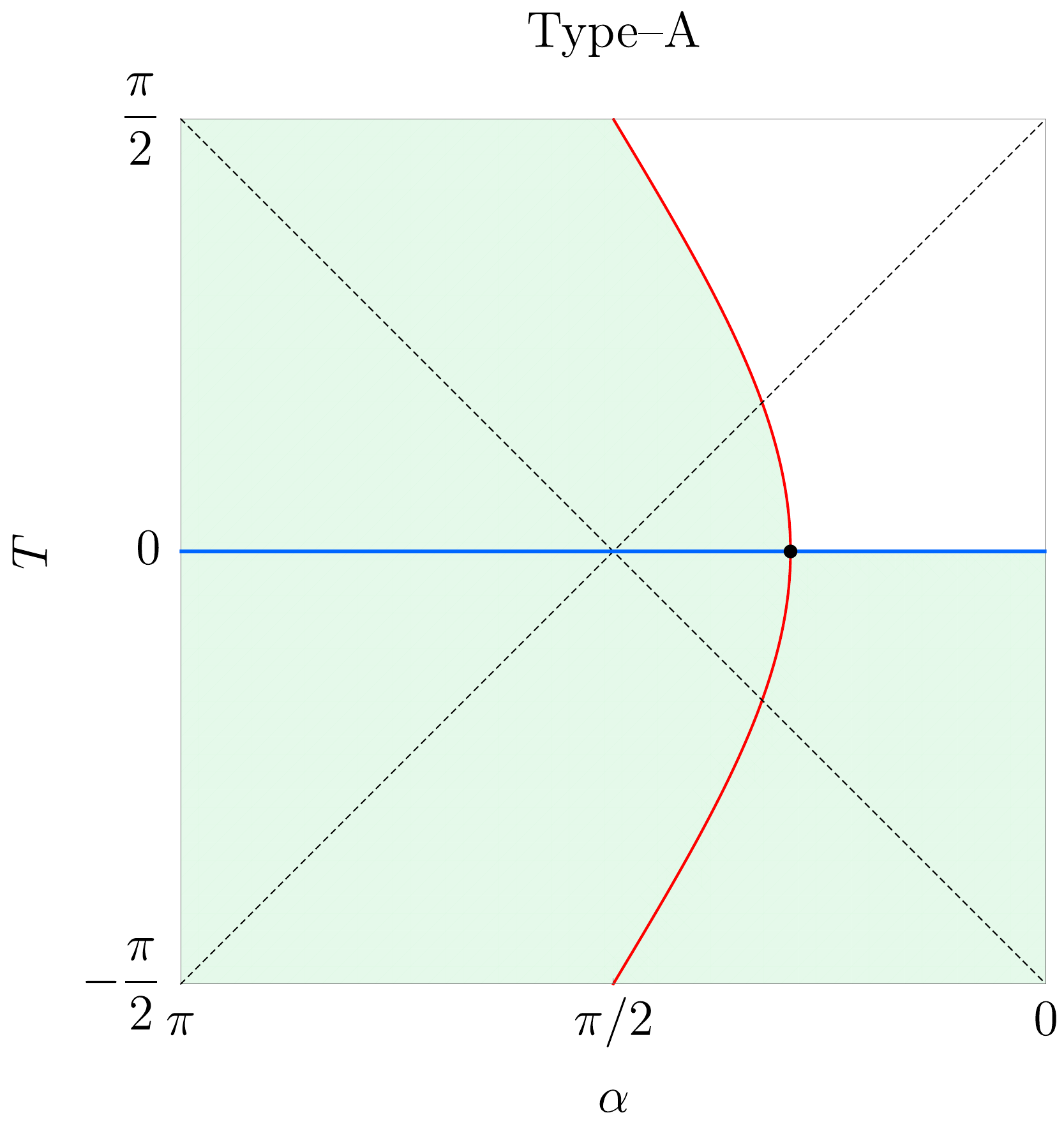}
  \qquad\qquad\qquad
  \includegraphics[width=0.35\textwidth]{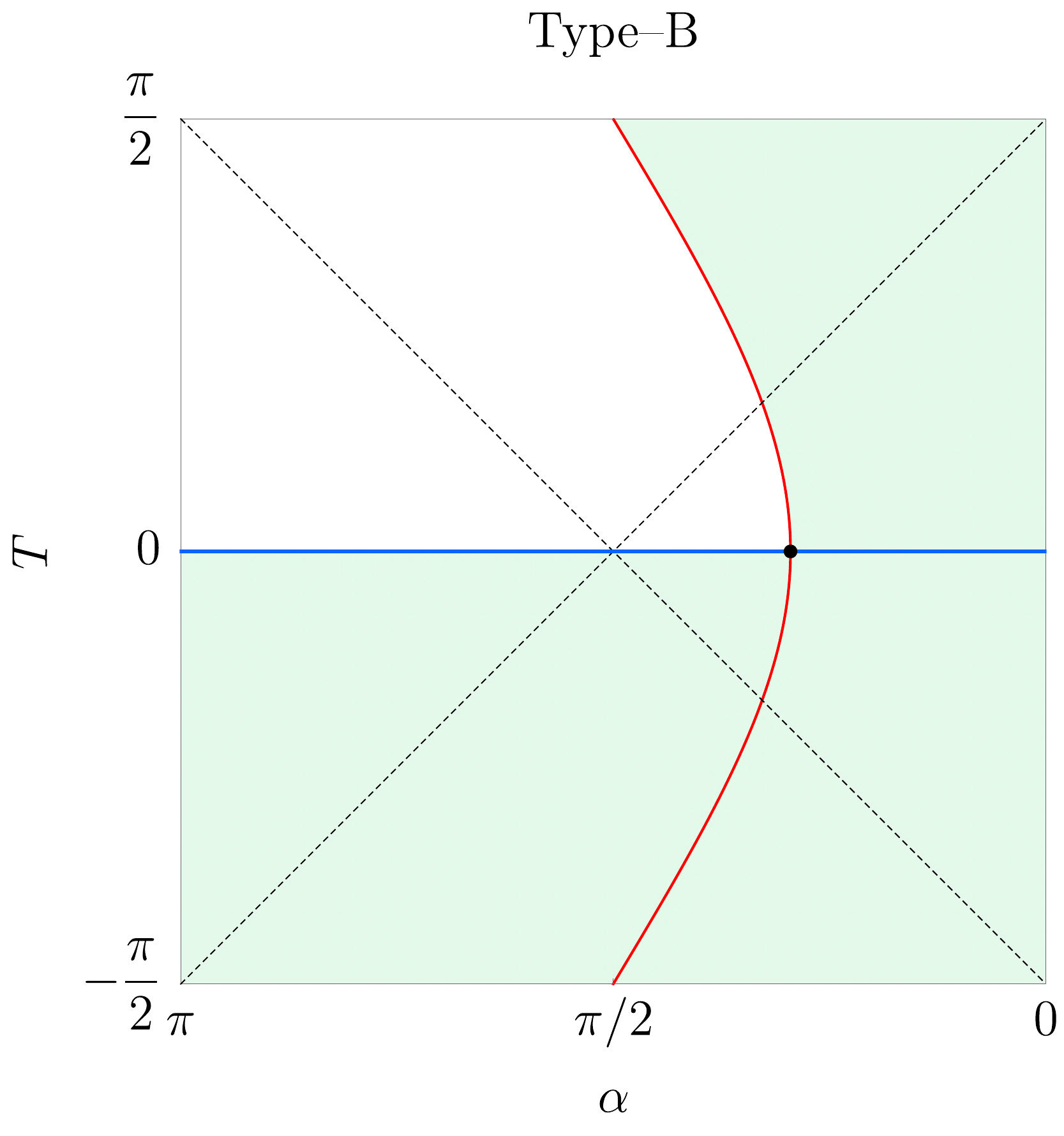}
  \caption{Unboosted Type--A and Type--B wall trajectories in red. The shaded green region is the parent spacetime and the wall nucleates at the black dot along the de Sitter waist. For Type–A down-tunneling, the new vacuum occupies a small bubble, as in field theory, whereas for Type–B it replaces most of the parent sphere. The diagram for Type--A up-tunneling is the same as for Type--B.
  }
  \label{fig:unboosted}
\end{figure*}
We clearly see that for Type--B, more than half of the dS space disappears upon nucleation.

\begin{figure*}[t]
  \centering
  \includegraphics[width=0.31\textwidth]{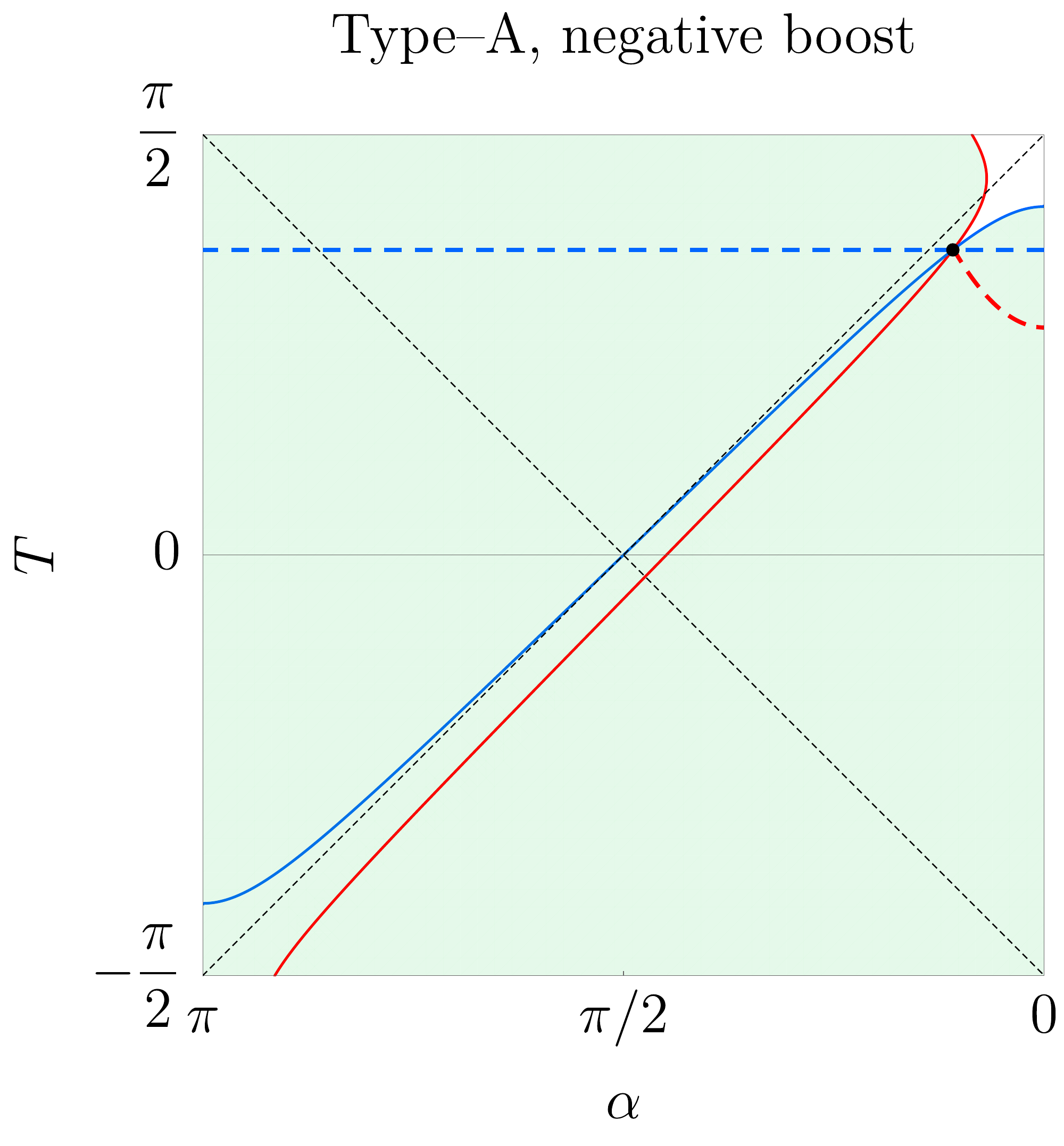}
  \hfill
  \includegraphics[width=0.31\textwidth]{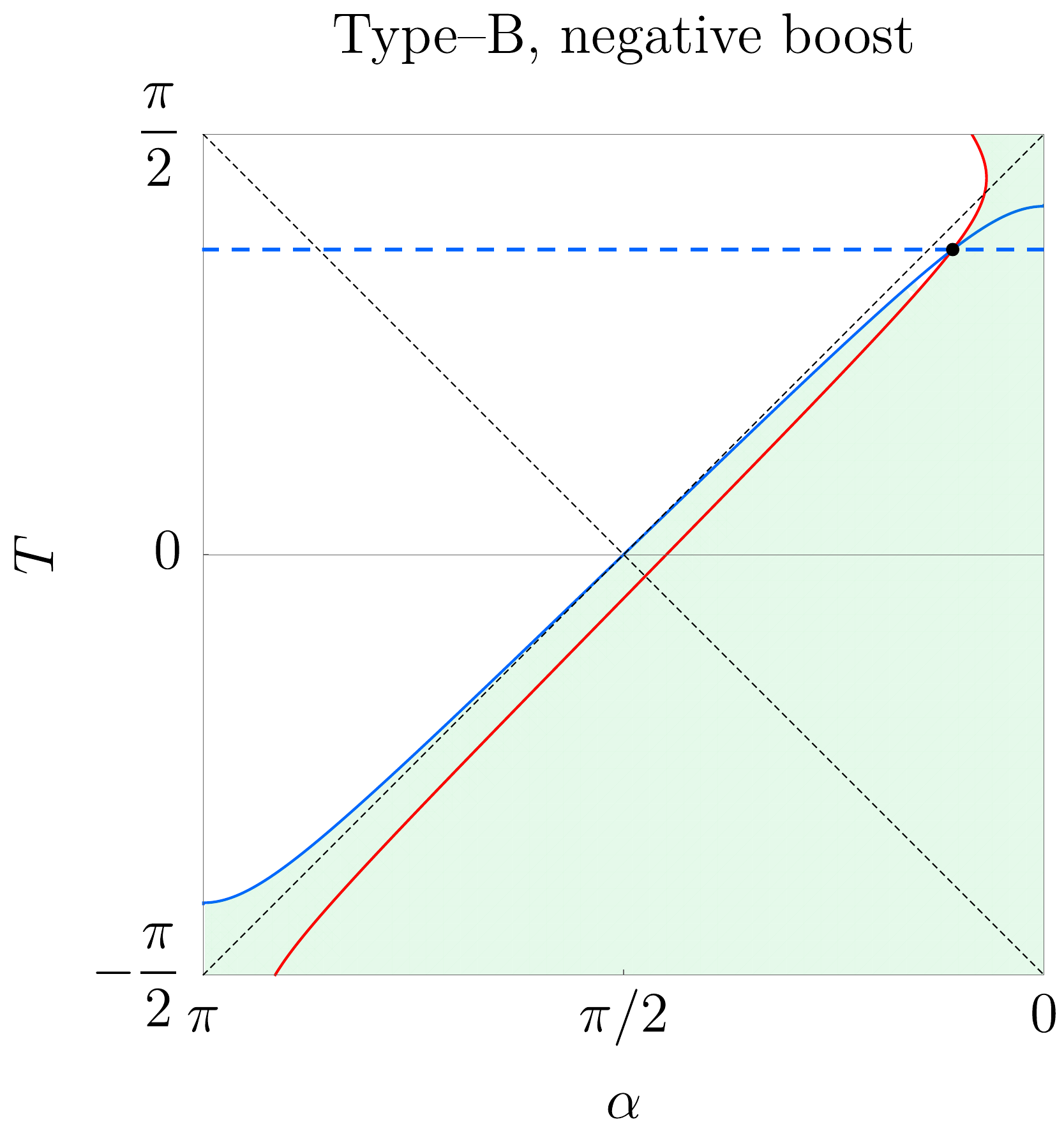}
  \hfill
  \includegraphics[width=0.31\textwidth]{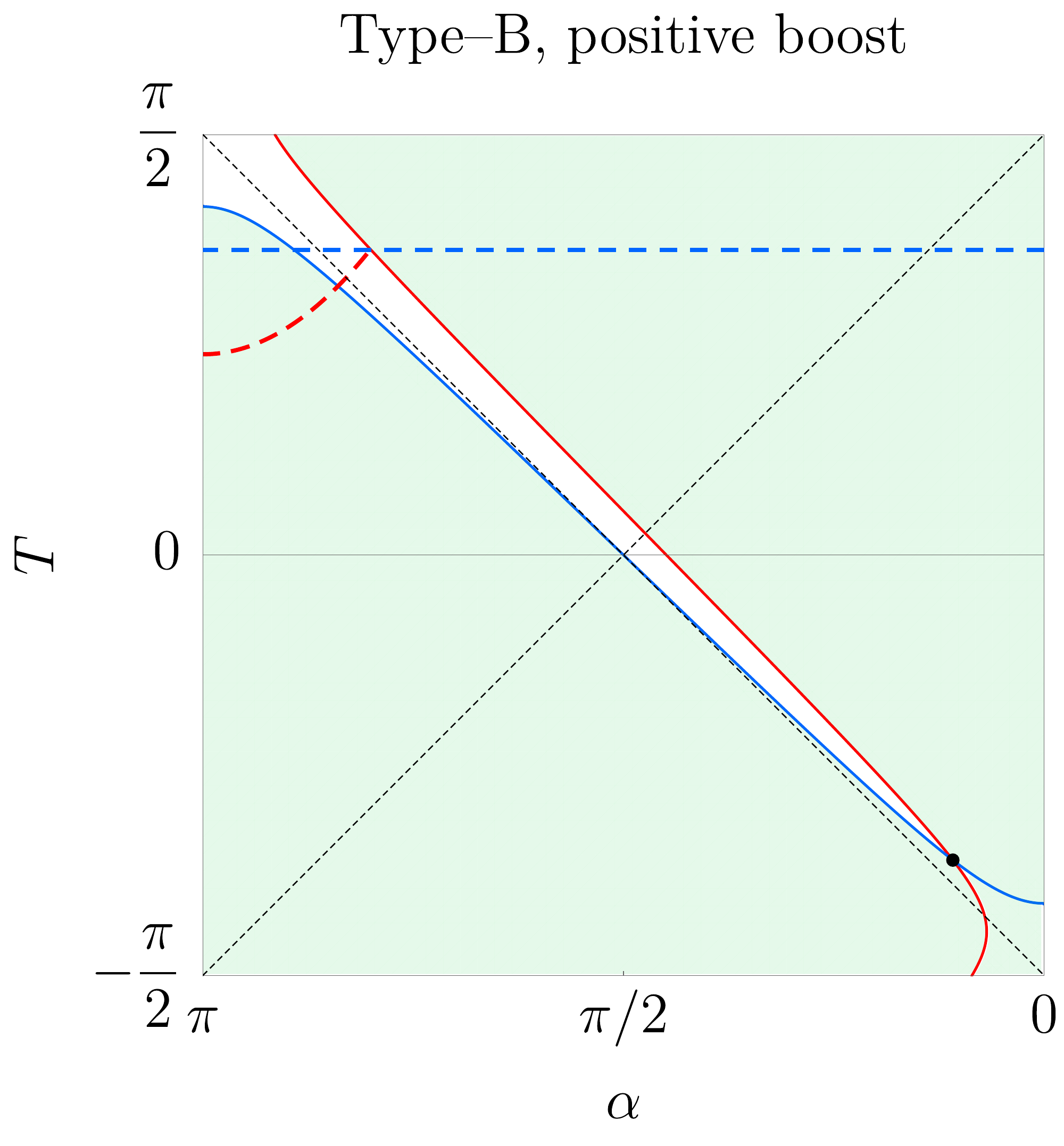}
\caption{Wall trajectories (solid red) for Type--A with a negative boost (left) and Type--B with the same (middle) and a positive boost (right). Black dots mark the CDL nucleation points on the boosted waist (solid blue). 
Dashed lines show the late-time surface (blue) and tentative off-shell trajectories (red).}
  \label{fig:boosted}
\end{figure*}

\paragraph{Late-time geometry---}
Since de Sitter space is maximally symmetric, one would expect tunneling at late times to be the same as at early times. 
However, we want to start with a large spatial sphere in a vacuum with no bubbles present and then calculate nucleation rates.
To do so, we must go beyond the CDL geometry of Fig.~\ref{fig:instantons}, which describes bubble nucleation only at the ‘dS waist’, where the spatial dS sphere is smallest.
As far as the on-shell part of the trajectory is concerned one realizes that, as shown in \cite{Coudarchet:2026evb} (see also~\cite{Kodama:2002kj}), all possible Lorentzian bubble trajectories can be obtained by boosting the CDL trajectories of Fig.~\ref{fig:unboosted}.
A `negative boost' of the Type--A trajectory leads to the leftmost diagram of Fig.~\ref{fig:boosted}.
The dashed blue line depicts an arbitrary late-time surface, where we want the nucleation to occur. The solid blue line is the boosted waist. 
The dashed red line stands for a tentative off-shell trajectory of the domain wall.
The black dot represents the boosted nucleation point, which coincides with the endpoint of the dashed red line in this geometry. This is a completely satisfactory physical picture of Type--A down-tunneling late-time bubble nucleation, supporting the applicability of the CDL result. 

By contrast, an analogous boost for the Type--B trajectory (cf.~the middle diagram of Fig.~\ref{fig:boosted}) leads to a geometry where at late times most of the parent de Sitter is removed.
The naive exponential suppression is enormous because the domain wall would have to cross the equator of an exponentially large sphere before going on shell.
We thus consider a `positive boost' next, which leads to the rightmost diagram in Fig.~\ref{fig:boosted}.
On a fixed constant-$T$ late-time surface, larger boosts decrease the bubble size. 
However, the initial on-shell bubble can never be smaller than a full Hubble patch of the parent dS.
Thus, one may expect late-time Type--B bubbles to form at just above the horizon scale and then follow a `strongly boosted' trajectory as shown in Fig.~\ref{fig:boosted} on the right.
As before, a tentative off-shell trajectory of the wall is shown as a red dashed line.
Crucially, the black dot of the original CDL geometry has been pushed far into the past by the boost. It is no longer the endpoint of the tentative off-shell trajectory, such that it is not clear why the CDL analysis should apply.

The purpose of this Letter is to resolve this problem by providing a simple and clear geometric understanding of Type--B transitions.\footnote{The problem and its resolution are the same for Type--A up-tunneling \cite{Coudarchet:2026evb} but, for definiteness, we will refer to the Type--B processes only.} We first explain our Hamiltonian method and then demonstrate how bubbles dynamically cross the horizon -- the key issue left open in \cite{Coudarchet:2026evb}. Technical details of the Hamiltonian analysis are found in~\cite{Coudarchet:2026evb}.

\paragraph{Hamiltonian tunneling---}
We will do so by using a Hamiltonian approach
\cite{Coudarchet:2026evb} (see also \cite{Fischler:1989se,Fischler:1990pk,DeAlwis:2019rxg,Cespedes:2020xpn,Cespedes:2023jdk}\footnote{These earlier references apply the Hamiltonian analysis to the original CDL process and not to the distinct late-time process in which we are interested and which is crucial for the multiverse.}).
While \cite{Coudarchet:2026evb} treats both bubbles of nothing (BoN) \cite{Witten:1981gj,Horowitz:2007pr,Yang:2009wz,Brown:2011gt,Blanco-Pillado:2016xvf,GarciaEtxebarria:2020xsr,Dibitetto:2020csn,Cespedes:2020xpn,Draper:2021qtc,Angius:2022aeq,Hassfeld:2023kpu,Blanco-Pillado:2023aom} and proper dS--to--dS transitions, we will here only consider the BoN. This is sufficient to make all essential physics points. The relevant instanton geometries are as in Fig.~\ref{fig:instantons}, but with the white side representing `nothing' rather than the new dS.
The system we consider is the parent dS with a spherical hole, bounded by an end-of-the-world brane.
The corresponding Lorentzian action consists of
Einstein--Hilbert, extrinsic-curvature, and tension terms. We use a small-angle approximation
($\pi-\alpha\ll 1\text{ or }\alpha\ll 1)$ since our focus is on strongly boosted trajectories, as in Fig.~\ref{fig:boosted} on the right.\footnote{The resulting coordinate system is the dS flat-slicing.}
In the variable $R\equiv\sin(\alpha)/(H\cos(T))$, the action can be written as
\begin{align}
S&=8\pi\Mp^2\int\dd t\left[H^2R^3-R+R\dot R\arctanh(\dot R-HR)\right]\nonumber\\
&-4\pi \sigma\int\dd t R^2\sqrt{1-(\dot R-HR)^2}\,,
\end{align}
where $\Mp$ is the reduced Planck mass, $\sigma$ is the wall tension, and $t$ is a global time coordinate.

From this action, we derive the Hamiltonian as a function of $R$ and its canonical momentum $p$. Upon quantization, the Hamiltonian becomes a differential operator 
$\mathcal H$ which defines the Wheeler--DeWitt (WDW) or constraint equation \cite{DeWitt:1967yk,Banks:1984cw}\,\footnote{This strategy has also been followed, for example, in \cite{Ansoldi:1997hz}.}
\begin{align}
\mathcal H\psi(R)=\left(\cosh \kappa+HR\sinh \kappa+\xi R\right)\psi(R)=0 \label{cone}
\end{align}
with
\begin{align}
\xi\equiv\frac{\sigma}{2\Mp^2}\,,\quad \kappa\equiv\frac{p}{8\pi\Mp^2R}-HR\,,\quad p\equiv -i\frac{\partial}{\partial R}\,.
\label{bcone}
\end{align}
Appealing to the WKB approximation \cite{CarrilloGonzalez:2017eii}, one can derive a function $p=p(R)$ from \eqref{cone}.
Its imaginary part allows for a standard quantum-mechanical calculation 
of the decay rate:
\begin{equation}
\Gamma\sim\exp(-B)\,,\qquad B=\int_0^{R_{\rm on-shell}}2\,\Im p\,\,\dd R\,,    
\label{int}
\end{equation}
with $R_{\rm on-shell}$ the turning point.
For Type--A ($\xi<0$), $R_{\rm on-shell}$ is the critical radius $\Rc$ of the BoN defined as
\begin{equation}
\Rc^2=\frac{1}{\xi^2+H^2}\,.\label{eq:R_c_BON}
\end{equation}
For Type--B ($\xi >0$), $R_{\rm on-shell}=H^{-1}$, i.e.,~the parent dS radius.

The explicit form of $\Im p$, derived from the constraint in \cite{Coudarchet:2026evb}, reads
\begin{equation}
\frac{\Im p}{8\pi\Mp^2}=R\left[\theta(\Rc-R)\arctan\left(-\frac{\sqrt{1-\frac{R^2}{\Rc^2}}}{\xi R}\right)+\delta\right]\,,   
\end{equation}
with $\delta=0,\pi$ for Type--A and Type--B, respectively. In both cases, the integral in \eqref{int} gives precisely the CDL result:
\begin{equation}
B=\frac{4\pi^2\Mp^2}{H^2}\left(1+\frac{\xi}{\sqrt{H^2+\xi^2}}\right)=B_{\rm CDL}\,.    
\end{equation}
Analytic arguments explain this agreement on a technical level \cite{Coudarchet:2026evb},  but a deeper conceptual understanding remains a goal for the future.

\paragraph{The near-horizon regime---}
We now focus on Type--B, which has remained somewhat mysterious. 
The WKB wavefunction decays exponentially from $R=0$ to $R=H^{-1}$.
In the vicinity of
the turning point $R=H^{-1}$, which defines the cosmological horizon, all the infinitely many derivatives of $\mathcal{H}$ become important.
It therefore remains unclear whether bubbles dynamically cross the horizon and emerge as growing, on-shell configurations on the other side.
In the following, we establish this interpretation by studying the WDW equation in this region in more detail and deriving a non-vanishing probability current through the horizon.

In terms of the variables
\begin{align}
\begin{split}
    &r\equiv HR\,,\quad x\equiv\frac{r^2-1}{2}\,,\quad \lambda \equiv\frac{\xi}{H}\\
    &b\equiv\frac{1-r}{2}\,,\quad 
    a\equiv\frac{1+r}{2}\,,\quad \epsilon \equiv\frac{H^2}{8\pi\Mp^2}\ll 1\,,
\end{split}
\end{align}
the WDW equation takes the form
\begin{equation}
\left[a(x)e^\kappa+b(x)e^{-\kappa}+\lambda r(x)\right]\psi(x)=0\,.  
\label{abe}
\end{equation}

Crucially, the variable $\kappa$ from \eqref{bcone} now takes the form
$\kappa=-i\epsilon\partial_x-\sqrt{1+2x}$, consistently with the transition from $R$ to $x$. We can simplify \eqref{abe} further by replacing
\begin{align} 
\kappa=-i\epsilon\partial_x-\sqrt{1+2x}\qquad\to \qquad
k\equiv-i\epsilon\partial_x\,.
\label{bbe}
\end{align} 
The resulting WDW equation is equivalent since the shift by a function of $x$ can be absorbed in the phase of the wavefunction. For simplicity, we keep calling it $\psi(x)$.
Solving \eqref{abe} with \eqref{bbe} for the classical momentum $k_{\rm cl}$ yields $k_{\rm cl}\simeq \log(x/2\lambda)$ for $|x|\ll\min\{1,\lambda^2\}$.
Near the horizon, $|k_{\rm cl}|\to\infty$ and all the infinitely many derivatives in $\mathcal{H}$ become important for determining $\psi(x)$.

Furthermore, the WKB approximation, defined by the wavefunction
\begin{align}
    \psi_{\rm WKB}= A\exp\left(\frac{i}{\epsilon}\int^x k_{\rm cl}(x')\dd x'\right)\,,\quad A={\rm const.}\,,\label{eq:WKB_wavefunction}
\end{align}
breaks down.
To determine the region where \eqref{eq:WKB_wavefunction} ceases to be a good solution to \eqref{abe}, we note that the exponential operators in \eqref{abe} act as shifts
\begin{align}
    \exp(\pm k)\psi(x)=\exp(\mp i\epsilon\partial_x)\psi(x)=\psi(x\mp i\epsilon)\label{eq:shifts}
\end{align}
on wavefunctions. 
Applied to \eqref{eq:WKB_wavefunction}, we find
\begin{align}
    \begin{split}
        &\exp(\mp i\epsilon \partial_x)\psi_{\rm WKB}= A\exp\left(\frac{i}{\epsilon}\int^{x\mp i\epsilon}k_{\rm cl}(x')\dd x'\right)\\
        &=\exp\left(\pm k_{\rm cl}(x) - \frac{i\epsilon}{2}\partial_x k_{\rm cl}(x)+ \cdots\right)\psi_{\rm WKB}(x)\,.
    \end{split}
\end{align}
We thus see that \eqref{eq:WKB_wavefunction} fails to be a good approximate solution to \eqref{abe} if\,\footnote{We note that since $\epsilon\ll 1$, the WKB approximation breaks down on sub-Planckian scales and hence the region of WKB failure is much smaller than the expected thickness of the domain wall itself.} 
\begin{align}
    |\epsilon\partial_xk_{\rm cl}(x)|\gtrsim 1 \quad \Rightarrow \quad |x|\lesssim \epsilon\,.\label{eq:WKB_breakdown_condition}
\end{align}

While operator ordering ambiguities do not play a role in the WKB regime, an ordering needs to be established when going beyond.
We choose the Weyl ordering
\begin{equation}
a(x)e^k\to e^{\frac{k}{2}}a(x)e^{\frac{k}{2}}\,,\quad b(x)e^{-k}\to e^{-\frac{k}{2}}b(x)e^{-\frac{k}{2}}\,,\label{eq:Weyl_ordering}
\end{equation}
which, upon using \eqref{eq:shifts}, turns the WDW equation \eqref{abe} into the difference equation\footnote{We could also employ more general Hermitian orderings, like $f(x)e^{\pm k}\to\half\left[e^{\pm\eta k}f(x)e^{\pm(1-\eta) k}+e^{\pm(1-\eta) k}f(x)e^{\pm \eta k}\right]$. While this changes the form of the difference equation, the near-horizon approximation we turn to in Eq.~\eqref{eq:near_horizon} remains the same.}
\begin{equation}
a(x-i\epsilon/2)\psi(x-i\epsilon)+b(x+i\epsilon/2)\psi(x+i\epsilon)+\lambda r(x)\psi(x)=0\,.
\label{deq}
\end{equation}

We now want to solve \eqref{deq} in the near-horizon regime $|x|\lesssim \epsilon$  where the WKB approximation breaks down. 
We will be able to find a simple solution in the region $|x|\ll \min\{1,\lambda^2\}$, allowing for sufficient overlap with the WKB regime treated in \cite{Coudarchet:2026evb} if $\epsilon\ll \lambda^2$, which we assume in the following.\footnote{For $\epsilon\ll\lambda^2$, the near-horizon region $|x|\lesssim \epsilon$ is well separated from the critical bubble radius $x_c=-\lambda^2/(2(1+\lambda^2))$, allowing for the simplification \eqref{eq:near_horizon} of \eqref{deq}.
This regime may be natural from a particle physics point of view. Indeed, $\epsilon/\lambda^2\sim V^2/(\sigma^2\Mp^2)$, with $V$ the energy density of the parent dS, is suppressed by $\Mp^2$.}
In this region, the difference equation \eqref{deq} becomes\footnote{
The truncation is self-consistent: Evaluating \eqref{eq:near_horizon} at $x-i\epsilon$ gives $\psi(x-i\epsilon)=\frac{x-i\epsilon/2}{2\lambda}\,\psi(x)$.
Since $a,r\simeq1$, the first term of \eqref{deq} is therefore suppressed relative to $\lambda r\psi$ by $\mathcal{O}((|x|+\epsilon)/\lambda^2)$. Its omission is thus justified for small $|x|$ and $\epsilon\ll\lambda^2$, including the region where WKB breaks down.}
\begin{equation}
\label{eq:near_horizon}
\lambda\psi(x)-\frac{x+i\epsilon/2}{2}\psi(x+i\epsilon)=0\,,   
\end{equation}
which has the exact solution
\begin{align}
\psi(x)=P(x)\frac{\exp\left[-i\frac{x}{\epsilon}\log\left(\frac{2\lambda}{\epsilon}\right)\right]\exp\left(-\frac{\pi x}{2\epsilon}\right)}{\Gamma\left(\half-i\frac{x}{\epsilon}\right)}\,, \label{eq:full_sol}
\end{align}
with $P$ an arbitrary function satisfying $P(x)=P(x+i\epsilon)$.

As promised, we can match the exact small-$x$ solution to the WKB wavefunction in the region $\epsilon\ll |x| \ll \min\{1,\lambda^2\}$.
For $|x|/\epsilon\gg 1$, we can apply 
Stirling's formula to the $\Gamma$-function, finding the wavefunctions outside and inside the horizon:
\begin{align}
\begin{split}
    \psi_{\rm out}(x)&\simeq\frac{P(x)}{\sqrt{2\pi}}\exp\left[i\frac{x}{\epsilon}\left(\log\left(\frac{x}{2\lambda}\right)-1\right)\right]\,,\\
    \psi_{\rm in}(x)&\simeq \frac{P(x)}{\sqrt{2\pi}}\exp\left[i\frac{x}{\epsilon}\left(\log\left(\frac{|x|}{2\lambda}\right)-1\right)\right]e^{-\frac{x\pi}{\epsilon}}\,.
\end{split}\label{eq:psi_in_and_out}
\end{align}
After the phase factor discussed below Eq.~\eqref{bbe} is restored, these wavefunctions match the WKB solutions of Ref.~\cite{Coudarchet:2026evb} for $P={\rm const.}$, such that we take $P=1$ from now on.
The expressions \eqref{eq:psi_in_and_out} describe an outgoing wavefunction outside the horizon and an exponentially damped (towards larger $x$ values) wavefunction inside the horizon. 
Importantly, the solution \eqref{eq:full_sol} is smooth at the horizon.

\paragraph{Probability current---}
Finally, we want to derive a conserved probability current, further strengthening the case for a physical flux of bubbles from inside to outside the horizon.
In this context, higher-derivative Hamiltonians require a careful treatment, see e.g.~\cite{Struyve:2008usd,dodin2014geometricviewnoneikonalwaves,Aliffi_2025}. 
As we demonstrate in App.~\ref{app:current}, a natural conserved current $j$ for a single WKB-type solution is defined as
\begin{align}
j=\frac{\H(\ol k)-\H(k)}{\ol k-k}\rho\,,\qquad \rho=|\psi|^2\,.    
\label{curd}
\end{align}
Since the constraint enforces $\H(k)=\H(\ol k)=0$, a nonzero current can only arise in the limit $k\to\ol k$, taken before imposing the constraint.
Clearly, this is relevant only for real $k$, i.e.,~on shell. One may then express the current as a derivative:
\begin{equation}
j=\partial_k\H(k)\rho\,.
\end{equation}
With the Hamiltonian defined by \eqref{abe}, \eqref{bbe} and $k_{\rm out}=\log\left(\frac{x}{2\lambda}\right)$, the current outside the horizon reads
\begin{equation}
j_{\rm out}=\frac{\lambda}{2\pi}\,.
\end{equation}

In the off-shell regime inside the horizon, finding $j$ requires more care. As in standard quantum mechanics, it takes a wavefunction built from two WKB-type solutions to produce a non-vanishing current. The same logic leading to \eqref{curd} now implies (see again App.~\ref{app:current}):
\begin{align}
j = \partial_k\H(k)\ol \psi_{1}\psi_{2}+\text{c.c.}
\qquad \mbox{for} \qquad
\psi=\psi_{1}+\psi_{2}\,.
\end{align}
In other words, the current arises from the interference term between two exponential solutions with complex-conjugate momenta: $\ol{k}_1=k_2=k$.
An expansion of the full solution \eqref{eq:full_sol} in powers of $e^{\pi\frac{x}{\epsilon}}$ at $x<0$ reveals precisely this required structure:
\begin{align}
\psi_{\rm in}(x)\simeq\frac{1}{\sqrt{2\pi}}\exp&\left[i\frac{x}{\epsilon}\left(\log\left(-\frac{x}{2\lambda}\right)-1\right)+\cdots\right]\nonumber\\
\times&\left[e^{-\pi\frac{x}{\epsilon}}+\half e^{\pi\frac{x}{\epsilon}}+\cdots\right]\,.  
\end{align}
The momentum of the subdominant mode is conjugate to that of the leading WKB solution: $\ol{k}_{\rm in,2}=k_{\rm in,1}=\log\left(-\frac{x}{2\lambda}\right)+i\pi$. This implies
\begin{align}
j_{\rm in}&=\partial_k\H(k_{\rm in,2})\ol \psi_{\rm in,1}\psi_{\rm in,2}+\text{c.c.}=\frac{\lambda}{2\pi}=j_{\rm out}\,,
\end{align}
confirming the desired flow across the horizon.

\paragraph{Conclusions---}
In this Letter, we have established a Lorentzian description of late-time Type–B decay of de Sitter space.
Decays occur by the local nucleation of small, spherical domain walls which then grow off shell, passing through a classically forbidden region, before eventually going on shell.
This is not obvious for decays dominated by gravitational effects and occurring at late times, when the spatial dS sphere has become large.
In these cases, the minimal size for which a newly created bubble can go on shell is given by a full Hubble patch of the parent dS space.
We have shown that the domain walls dynamically cross the horizon of the parent dS by studying the infinite-derivative WDW equation of the domain wall system and computing a conserved probability current flowing through the horizon.
This quantitative understanding of the Lorentzian physical process of late-time dS vacuum decay cannot be achieved solely from the famous CDL analysis, which is based on Euclidean instanton geometries.
However, our decay rates agree with CDL at the level of exponential precision.
While the analysis here is restricted to bubbles of nothing, we strongly expect the same conclusions to apply to dS--to--dS transitions, as their decay rates behave similarly to the ones of BoNs at the WKB level \cite{Coudarchet:2026evb}.

\begin{acknowledgments}
\paragraph{Acknowledgments---}
This work was supported by Deutsche Forschungsgemeinschaft (DFG, German Research Foundation) under Germany's Excellence Strategy EXC 2181/1--390900948 (the Heidelberg STRUCTURES Excellence Cluster). B.H.~acknowledges the hospitality of the Aspen Center for Physics, where this work was performed in part.
The Aspen Center for Physics is supported by National Science Foundation grant PHY-2210452 and by a grant from the Simons Foundation (1161654, Troyer). BF is partially supported by Heising-Simons Foundation
‘Observational Signatures of Quantum Gravity’ QuRIOS collaboration grant. AI-assisted tools were used in developing and checking parts of the analytic treatment of the WDW equation. We have checked all the calculations for accuracy and take full responsibility for the results.
\end{acknowledgments}

\bibliographystyle{apsrev4-2}
\bibliography{references_Letter}

\section*{End Matter}

\appendix
\setcounter{secnumdepth}{2}

\section{Conserved current for higher-derivative Hamiltonians}
\label{app:current}

In this appendix, we derive an expression for the quantum mechanical probability current for higher-derivative Hamiltonians. 
We begin by deriving the current for a single mode and then generalize to interference between multiple modes.
\paragraph{Single exponential mode---}

Let 
\begin{align} 
\mathcal{H}=p^n\qquad \mbox{with}\qquad p=-i\epsilon\partial_x\equiv-i\epsilon\partial\,,
\end{align} 
with $\epsilon$ playing the role of $\hbar$, cf.~\eqref{bbe}.
To see how this Hamiltonian generates a conserved probability current, consider the Schr\"odinger equation
\begin{align}
    i\epsilon\partial_t\psi=\mathcal{H}\psi\,,
\end{align}
which implies
\begin{align}
\label{stapo}
\begin{split}
    i \epsilon\partial_t\rho &= i \epsilon\partial_t(\ol\psi \psi)=-\ol{(\mathcal{H}\psi)}\psi+\ol\psi(\mathcal{H}\psi)\\
&=-(i\epsilon)^n\left[ \left(\partial^n\ol\psi\right)\psi -\ol\psi\left((-\partial)^n\psi\right)\right]\,.
\end{split}
\end{align}
The right-hand side can be turned into a total derivative as follows: Start by rewriting the first term as
\begin{align} 
 \left(\partial^n\ol\psi\right)\psi = 
\partial\left(\left(\partial^{n-1}\ol\psi\right)\psi\right)-\left(\partial^{n-1}\ol\psi\right)\partial\psi\,.
\label{fste}
\end{align} 
Then proceed analogously with the second term on the right-hand side of \eqref{fste}:
\begin{align} 
\left(\partial^{n-1}\ol\psi\right)\partial\psi=\partial\left(\left(\partial^{n-2}\ol\psi\right)\partial\psi\right)- 
\left(\left(\partial^{n-2}\ol\psi\right)\partial^2\psi\right)\,.
\label{sste}
\end{align} 
Then, once again, apply the same rewriting to the second term on the right-hand side of \eqref{sste}. This can be continued until all derivatives end up acting on $\psi$, at which point the last term arising from this procedure cancels the second term on the right-hand side of \eqref{stapo}. The result is
\begin{align}
\begin{split}
\label{rhfi}
\partial_t\rho=&-(i\epsilon)^{n-1}\partial[\left(\partial^{n-1}\ol\psi\right)\psi-\left(\partial^{n-2}\ol\psi\right)\partial\psi\\
&+\left(\partial^{n-3}\ol\psi\right)\partial^2\psi-\cdots+\ol\psi(-\partial)^{n-1}\psi]\,.    
\end{split}
\end{align}
Now recall that, in the WKB approximation, one has
\begin{align}
    \psi=Ae^{\frac{i}{\epsilon}\int^xp(x')\dd x'}\,,\quad \ol \psi = \ol Ae^{-\frac{i}{\epsilon}\int^x \ol p(x')\dd x'}\,,
\end{align}
with $A$ approximately constant such that $\partial\to -i\ol p/\epsilon$ when acting on $\ol \psi$ and  $\partial\to i p/\epsilon$ when acting on $\psi$.
With this, \eqref{rhfi} implies the continuity equation 
\begin{align} 
\partial_t\rho + \partial j=0\,,
\end{align} 
with
\begin{align}
\begin{split}
j&=\rho\left[\ol p^{n-1}+\ol p^{n-2}p+\cdots+p^{n-1}
\right]\\
&=\rho\,\frac{\ol p^n-p^n}{\ol p -p}=\rho\,\frac{\mathcal{H}(\ol p)-\mathcal{H}(p)}{\ol p - p}\,.
\label{jfo}
\end{split}    
\end{align}
Here, $p=p(x)$ is the generally complex WKB momentum. In the on-shell regime, when $p$ is real, this simplifies to $j=\rho \,\partial_p \mathcal{H}(p)$. By linearity, using the WKB approximation, and relying on sufficiently fast convergence, this generalizes to any Hamiltonian of the form
\begin{align}
\mathcal{H}=\sum_{n=0}^\infty f_n(x)\,p^n\,.
\end{align}

We learn that, for our time-independent case discussed in the main text, a single WKB solution has no current if $p$ is complex. Indeed, $\mathcal{H}(p)=0$ by definition and, since the second argument $x$ of $\mathcal{H}$ and all numerical coefficients are real, we have
\begin{align} 
\mathcal{H}(\ol p)=\ol{ \mathcal{H}(p) } = 0\,.
\end{align} 
Thus, for $\ol p - p\neq 0$, Eq.~\eqref{jfo} implies $j=0$. This is avoided in two cases: In the on-shell region with real $p$ and for linear combinations of several exponential modes.

\paragraph{Interference---}

Indeed, a non-zero current can arise for a linear combination of two WKB solutions:
\begin{align} 
\begin{split}
	\psi \,\,&\equiv\,\, \psi_1+\psi_2\\
	&\equiv \,\,A_1(x)e^{\frac{i}{\epsilon}\int^xp_1(x')\dd x'}+A_2(x)e^{\frac{i}{\epsilon}\int^x p_2(x')\dd x'}\,.
\end{split}
\end{align}
Repeating the analysis of \eqref{stapo}--\eqref{jfo} with this $\psi$, one obtains a result built from four contributions: Two of the type of \eqref{jfo}, with $p\to p_1$ and with $p\to p_2$, and two cross terms. The first two vanish in our case, as explained above, while the cross terms give:
\begin{align} 
j=\ol\psi_1\psi_2\,\frac{\mathcal{H}(\ol p_1)-\mathcal{H}(p_2)}{\ol p_1-p_2}+\ol\psi_2\psi_1\,\frac{\mathcal{H}(\ol p_2)-\mathcal{H}(p_1)}{\ol p_2-p_1}\,.
\end{align} 
If the two momenta of the interfering WKB solutions which produce our current are complex conjugate of each other, i.e., if $p_1=\ol p_2$, the above result formally becomes ill-defined. However, by taking the limit $p_1\to \ol p_2$, one finds
\begin{align} 
j=\ol\psi_1\psi_2\,\partial_p \mathcal{H}(p)+\text{c.c.}
\end{align} 
with $p_2=p$ and $p_1=\ol p$.
\end{document}